\documentclass[aps,prl,twocolumn,superscriptaddress]{revtex4-1}
\usepackage{graphicx,amsmath,amssymb,bm}
\usepackage{braket}
\usepackage[
   bookmarks=true,
   colorlinks=true,
   hyperindex=true,
   citecolor=blue,
   linkcolor=blue,
   urlcolor=red
]{hyperref}

\begin{document}

\title{Geometry-dependent nonadditive spectra of three Rydberg atoms in a dual-species atom array}

\author{Kun-Peng Wang}
\email{wangkunpeng@wipm.ac.cn}
\affiliation{Innovation Academy for Precision Measurement Science and Technology, Chinese Academy of Sciences, Wuhan 430071, China}

\author{Yi Chen}
\affiliation{Innovation Academy for Precision Measurement Science and Technology, Chinese Academy of Sciences, Wuhan 430071, China}
\affiliation{School of Physical Sciences, University of Chinese Academy of Sciences, Beijing 100049, China}

\author{Xue-Yuan Wang}
\affiliation{National Key Laboratory of Computational Physics, Institute of Applied Physics and Computational Mathematics, Beijing 100088, China}

\author{Peng Zhang}
\affiliation{Innovation Academy for Precision Measurement Science and Technology, Chinese Academy of Sciences, Wuhan 430071, China}
\affiliation{School of Physical Sciences, University of Chinese Academy of Sciences, Beijing 100049, China}

\author{Yi-Bo Wang}
\affiliation{Innovation Academy for Precision Measurement Science and Technology, Chinese Academy of Sciences, Wuhan 430071, China}

\author{Feng Zhou}
\affiliation{Innovation Academy for Precision Measurement Science and Technology, Chinese Academy of Sciences, Wuhan 430071, China}
\affiliation{Wuhan Institute of Quantum Technology, Wuhan 430206, China}

\author{Min Liu}
\affiliation{Innovation Academy for Precision Measurement Science and Technology, Chinese Academy of Sciences, Wuhan 430071, China}
\affiliation{Wuhan Institute of Quantum Technology, Wuhan 430206, China}

\author{Peng Xu}
\affiliation{Innovation Academy for Precision Measurement Science and Technology, Chinese Academy of Sciences, Wuhan 430071, China}
\affiliation{Wuhan Institute of Quantum Technology, Wuhan 430206, China}

\author{Xiang Gao}
\email{gao_xiang@iapcm.ac.cn}
\affiliation{National Key Laboratory of Computational Physics, Institute of Applied Physics and Computational Mathematics, Beijing 100088, China}

\author{Xiao-Dong He}
\email{hexd@wipm.ac.cn}
\affiliation{Innovation Academy for Precision Measurement Science and Technology, Chinese Academy of Sciences, Wuhan 430071, China}
\affiliation{Wuhan Institute of Quantum Technology, Wuhan 430206, China}

\author{Ming-Sheng Zhan}
\email{mszhan@apm.ac.cn}
\affiliation{Innovation Academy for Precision Measurement Science and Technology, Chinese Academy of Sciences, Wuhan 430071, China}
\affiliation{Wuhan Institute of Quantum Technology, Wuhan 430206, China}
\affiliation{Hefei National Laboratory, Hefei 230088, China}

\date{\today}

\begin{abstract}
We report geometry-dependent nonadditive spectra of three individually positioned Rydberg atoms in a dual-isotope rubidium tweezer array. Species-selective excitation allows two outer $^{85}$Rb atoms to be prepared in a Rydberg state before spectroscopically probing the central $^{87}$Rb atom. For a principal-quantum-number difference $\Delta n=4$, the triple-excitation spectrum is approximately consistent with additive scalar pair shifts. For $\Delta n=2$, multiple resonances emerge whose positions and relative prominence depend on the interatomic separation and chain orientation. Direct diagonalization of a multichannel three-atom Hamiltonian containing only pairwise electric dipole interactions accounts for the principal trends of the measured resonance energies for $\Delta n=1$ and 2. The observed nonadditivity arises from internal-state mixing and geometry-dependent cross-pair couplings. These results establish a spectroscopic route to characterizing collective Rydberg interactions in few-atom systems and are relevant to conditional interactions and multiqubit operations in dual-species arrays.
\end{abstract}

\maketitle
The emergence of collective behavior from microscopic interactions is central to few- and many-body quantum physics. Three particles constitute the smallest system in which interaction pathways can connect distinct pairs. Efimov physics illustrates how three-body correlations emerge from resonant two-body scattering and a three-body boundary condition~\cite{kraemer,braaten}. A distinct many-body
physics arises when high-energy degrees of freedom are
eliminated: virtual excitation of higher orbitals produces
effective three- and higher-body terms in the low-energy
Hamiltonian even when the microscopic interactions are
pairwise~\cite{johnson2009,johnson2012}. Such terms have been resolved through coherent phase revivals in bosonic optical lattices~\cite{will2010}, precision spectroscopy of fermionic lattice clocks~\cite{goban2018} and trapped ions \cite{Monroe2023}. More recently, cavity-mediated virtual photon processes have been used to engineer explicit three- and four-body couplings between atomic momentum states~\cite{luo}.

Rydberg atoms provide a microscopic setting in which to explore these mechanisms with individually controlled particles.
Their large electric dipole moments generate resonant dipole--dipole couplings scaling as $R^{-3}$ and off-resonant van der Waals shifts~\cite{saffman,browaeysreview}.
The interactions are generally not scalar pair potentials: the tensor character of dipole coupling, fine-structure and Zeeman sublevels, and nearby F\"orster channels can generate strongly anisotropic eigenstates, attractive and repulsive branches, and resonant exchange ~\cite{walker,kiffner,paris-mandoki2016tailoring}.  Experiments on three individually controlled Rydberg atoms in optical tweezers have explored anisotropic blockade and coherent excitation transfer in different geometries~\cite{barredo2014,barredo2015}, while Borromean F\"orster resonances demonstrate correlated energy transfer requiring three participating atoms~\cite{faoro,tretyakov}.  When two interacting pairs share an atom, their operators act on overlapping internal-state spaces; their eigenenergies therefore need not be additive~\cite{cano}.  Recent proposals exploit phonon-mediated interactions~\cite{Gambetta}, Floquet engineering \cite{Lukin2025PRL,Lukin2026} or near-resonant electronic channels to engineer such operators~\cite{Samajdar}. Nonadditive three-atom Rydberg potentials were predicted by Cano and Fort\'agh~\cite{cano}, however, direct spectroscopic evidence for three individual atoms remains elusive.

Dual-species arrays are attractive here because the two species have distinct optical transitions, allowing each Rydberg level to be populated and probed independently~\cite{chen2026Rydberg,wei2026enhanced,anand2024dual,Takahashi2025,SaffmanRbCs2026,KKNi2026}. In particular, selecting different $nS$ levels enables control over the sign and internal-state dependence of interactions through nearby pair-state manifolds~\cite{shi2014entanglement,beterov2015rydberg,Browaeys2025exchange,LiZhai2026,CChen2026,chen2026Rydberg}. Understanding how these couplings combine in a three-atom system is relevant to conditional interactions and multiqubit gates~\cite{young2021asymmetric} and many-body phases \cite{Samajdar}.

In this work, we use this dual-isotope platform to record the collective resonance structure of three individually trapped Rydberg atoms and to examine how the two pairwise couplings combine in the three-atom system.
By exciting all three atoms into distinct Rydberg $nS$ states, we compare an approximately additive regime, where the principal quantum number differs by 4, with a multichannel regime in which $\Delta n=2$ and 1. We measure the dependence of the collective spectrum on distance and orientation and compare the observed resonance energies with numerical diagonalization. The measured spectra reveal nonadditive collective resonances whose geometry dependence originates from multichannel pairwise couplings; no explicit three-body fitting term is introduced.

\begin{figure*}[htbp]
\centering\includegraphics[width=0.6\textwidth]{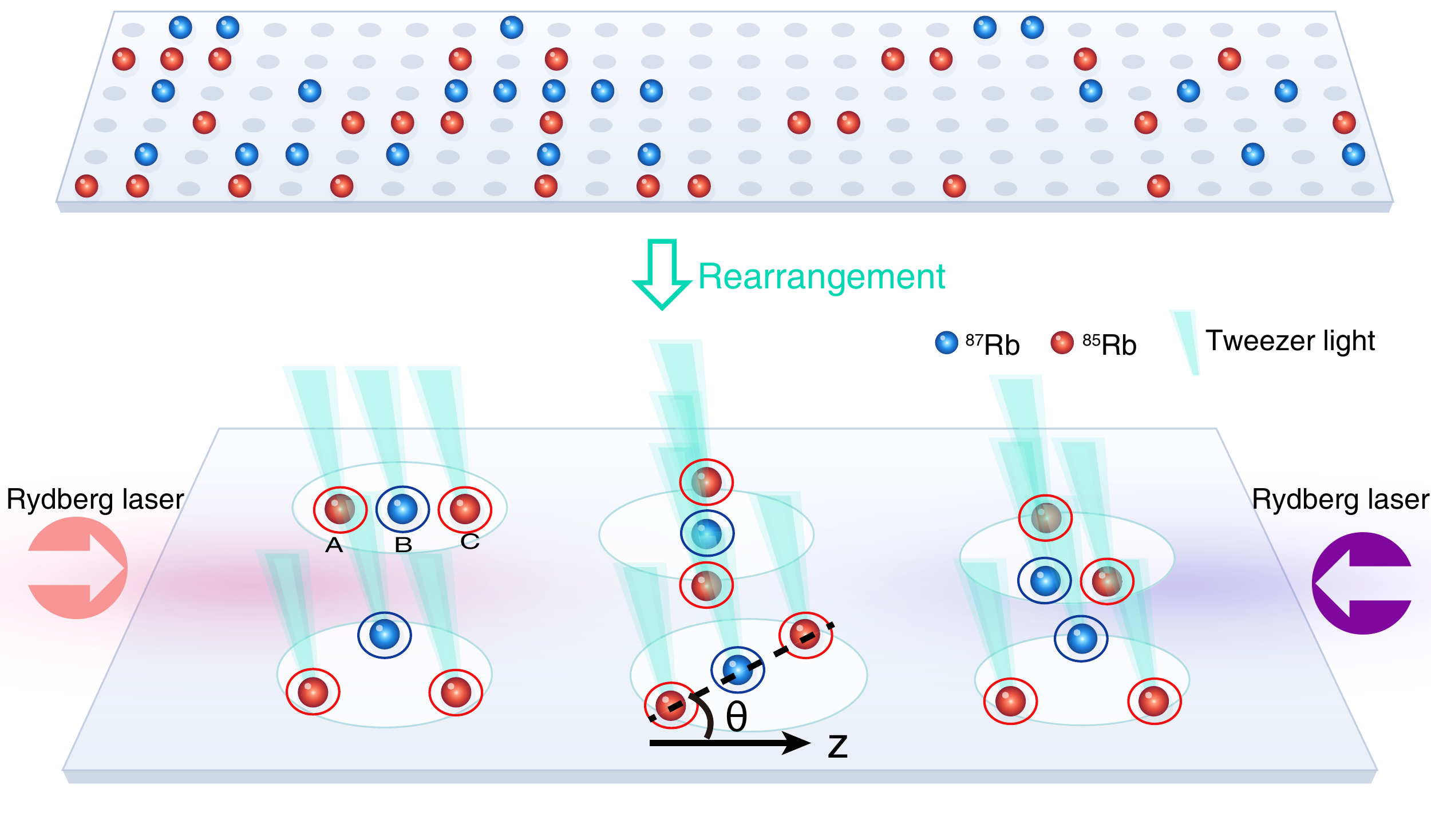}
\caption{Experimental scheme. A partially occupied dual-isotope tweezer array (top) is rearranged into selected three-atom configurations (bottom). Red and blue spheres denote $^{85}$Rb and $^{87}$Rb, respectively; cyan beams represent optical tweezers. Species-selective two-photon excitation through the $6P_{3/2}$ manifold prepares $^{87}$Rb in $|61S_{1/2},m_j=+1/2\rangle$ and $^{85}$Rb in $|n_2S_{1/2},m_j=-1/2\rangle$, with $n_2=60,59,65$ for $\Delta n=1,2,4$, respectively. The angle $\theta$ specifies the orientation relative to the magnetic-field quantization axis $z$. The schematic illustrates the flexibility of the geometry; the spectra reported here concern linear chains.}
\label{fig:fig1}
\end{figure*}

\textit{Experimental scheme.---} As illustrated in Fig.~\ref{fig:fig1}, we assemble $^{85}$Rb--$^{87}$Rb--$^{85}$Rb  chains using a dual-isotope optical-tweezer array~\cite{wei2026enhanced,chen2026Rydberg}. Distinct three-atom geometries are rearranged from initially loaded dual-species arrays. We label the three fixed sites $A,B,C$, with $A$ and $C$ occupied by the same isotope ($^{85}$Rb atoms).
All measurements are carried out in a $7.17$ G magnetic field applied along
$z$, which fixes the quantization axis.
We use the two-color scheme of Ref.~\cite{chen2026Rydberg} to drive the 420-nm and 1013-nm transitions of the two isotopes separately, so that each isotope reaches its selected Rydberg state without exciting the other.
The central atom is excited to $61S_{1/2}$ with $m_j=+1/2$, and the outer atoms to $n_2S_{1/2}$ with $m_j=-1/2$. The nearest-neighbor spacing is denoted by $R$, so that $R_{AB}=R_{BC}=R$ and $R_{AC}=2R$. We compare chains parallel ($\theta=0^\circ$) and perpendicular ($\theta=90^\circ$) to the quantization axis.

We first apply a resonant $\pi$ pulse to the $A$ and $C$ atoms to excite them to Rydberg states and subsequently scan the two-photon detuning of the central atom. The measured triple-excitation probability $P_{rrr}$ probes the resonances accessible from this preparation. For comparison, the single-atom Rydberg resonance defines zero detuning. The two-atom reference $P_{rr}$ is recorded with only one outer atom (site $A$ or $C$) and the central atom $B$ participating; the second outer atom is absent from the reference, so that the $A$--$C$ pair interaction does not contribute. In a scalar pair-shift model, the central-atom transition is shifted by the sum of its interactions with the two outer atoms; the outer-pair energy cancels between the initial and final configurations upon excitation of the central atom.

\begin{figure}[htbp]
\centering\includegraphics[width=0.48\textwidth]{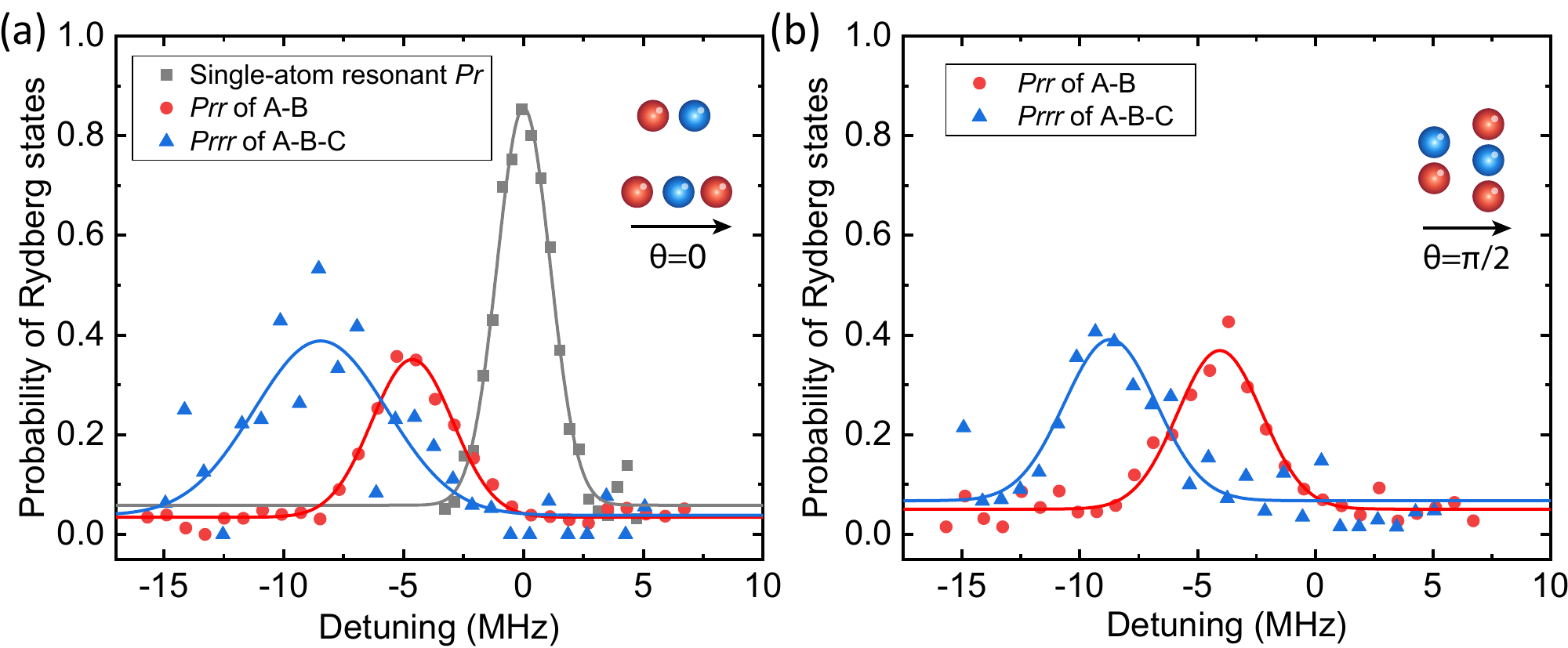}
\caption{Approximately additive spectra for $\Delta n=4$ ($65S$--$61S$--$65S$). (a) Parallel and (b) perpendicular chains at nearest-neighbor spacing $R=4.88\,\mu$m. Red circles and blue triangles show measured double- and triple-excitation probabilities, respectively; gray squares in (a) show the single-atom reference. Solid curves are fits used to extract the peak centers. Insets depict the isotope arrangement and orientation relative to $z$. The dominant three-atom resonance is displaced by approximately twice the pair resonance shift in both orientations. The fitted peaks in panel (a) [panel (b)] are $-4.64(6)$ [$ -4.05(11)$] MHz and $-8.46(39)$ [$ -8.71(22)$] MHz for the $A$--$B$ pair and the three-atom $A$--$B$--$C$ resonance, respectively.}
\label{fig:fig2}
\end{figure}

\begin{figure*}[htbp]
	\centering\includegraphics[width=0.96\textwidth]{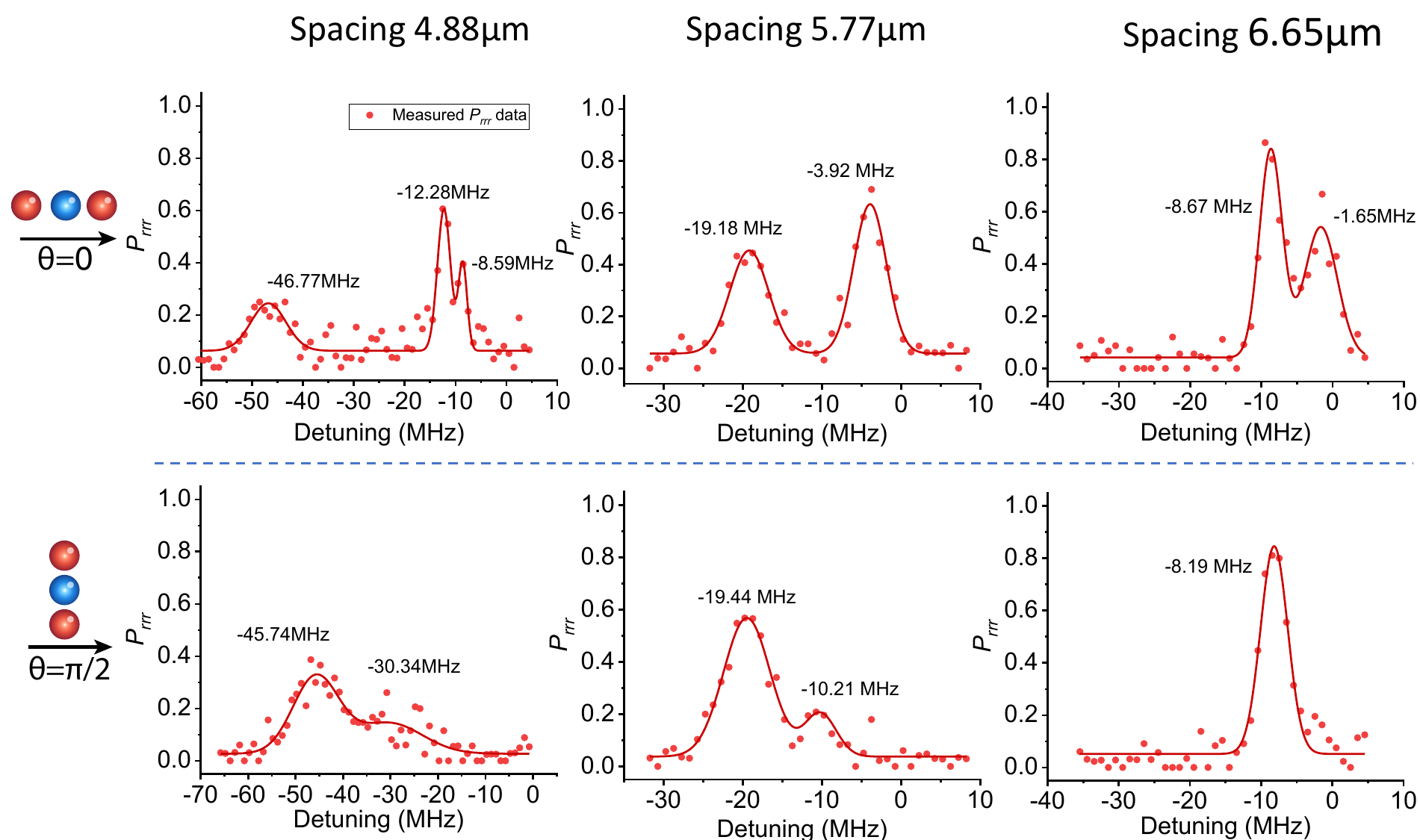}
	\caption{Distance- and orientation-dependent triple-excitation spectra for $\Delta n=2$ ($59S$--$61S$--$59S$). Columns correspond to nearest-neighbor spacings $R=4.88$, $5.77$, and $6.65\,\mu$m; the upper and lower rows correspond to $\theta=0^\circ$ and $90^\circ$, respectively. Red points are measured $P_{rrr}$ values and red curves are fits used to extract the peak centers. Labels give the resonance positions in MHz relative to the single-atom resonance; the quoted positions are the fitted peak centers. The number of resolved features, their separations, and their relative amplitudes evolve with distance and orientation.}
	\label{fig:fig3}
\end{figure*}

\textit{Additive and nonadditive spectra.---} Fig.~\ref{fig:fig2} establishes the approximately additive reference regime. To quantify the deviation from additivity, we compare the three-atom resonance shift with the sum of the two pair shifts,
\begin{equation}
\Delta_{\mathrm{NA}}=\delta_{ABC}-(\delta_{AB}+\delta_{BC}),
\end{equation}
where $\delta_{ABC}$ is the measured three-atom resonance shift and $\delta_{AB}$, $\delta_{BC}$ are the corresponding pair shifts. For the symmetric chain, $\delta_{AB}=\delta_{BC}=\delta_{\mathrm{pair}}$, and hence $\Delta_{\mathrm{NA}}=\delta_{ABC}-2\delta_{\mathrm{pair}}$. For $\Delta n=4$, the pair spectrum is dominated by an attractive resonance near $-4.6$ MHz, while the three-atom resonance occurs near $-8.5$ MHz. The fitted peak positions give $\Delta_{\mathrm{NA}}=0.82(41)$ MHz for the parallel chain and $\Delta_{\mathrm{NA}}=-0.61(31)$ MHz for the perpendicular chain, i.e., a deviation that is significant only at the $\sim 2\sigma$ level; we therefore describe this regime as approximately additive rather than strictly additive. No additional dominant feature is resolved, consistent with a scalar description at the experimental resolution. This example shows that, when exchange is weak and the pair shifts are nearly scalar, the central-atom shift is approximately the sum of its two pair shifts. The nonadditivity of the potentials appears when the potential operator mixes strongly different states of the same zero-order energy~\cite{cano}, as discussed below.

For $\Delta n=2$, Fig.~\ref{fig:fig3} reveals a qualitatively different response. At $R=4.88\,\mu$m, the parallel chain exhibits features labeled $-46.77$, $-12.28$, and $-8.59$ MHz, whereas the perpendicular chain exhibits features near $-45.74$ and $-30.34$ MHz. At $R=5.77\,\mu$m, two features are resolved in each orientation, near $-19.18$ and $-3.92$ MHz for the parallel chain and $-19.44$ and $-10.21$ MHz for the perpendicular chain. At $R=6.65\,\mu$m, the parallel spectrum retains two features ($-8.67$ and $-1.65$ MHz), while the perpendicular spectrum is dominated by a resonance near $-8.19$ MHz. These observations show that both the splitting and the visibility of collective resonances depend on geometry. In this multichannel regime the spectrum cannot be characterized by a single scalar nonadditivity parameter; instead, we compare the full measured peak pattern with the calculated eigenbranches below.

\begin{figure}[htbp]
\centering\includegraphics[width=0.48\textwidth]{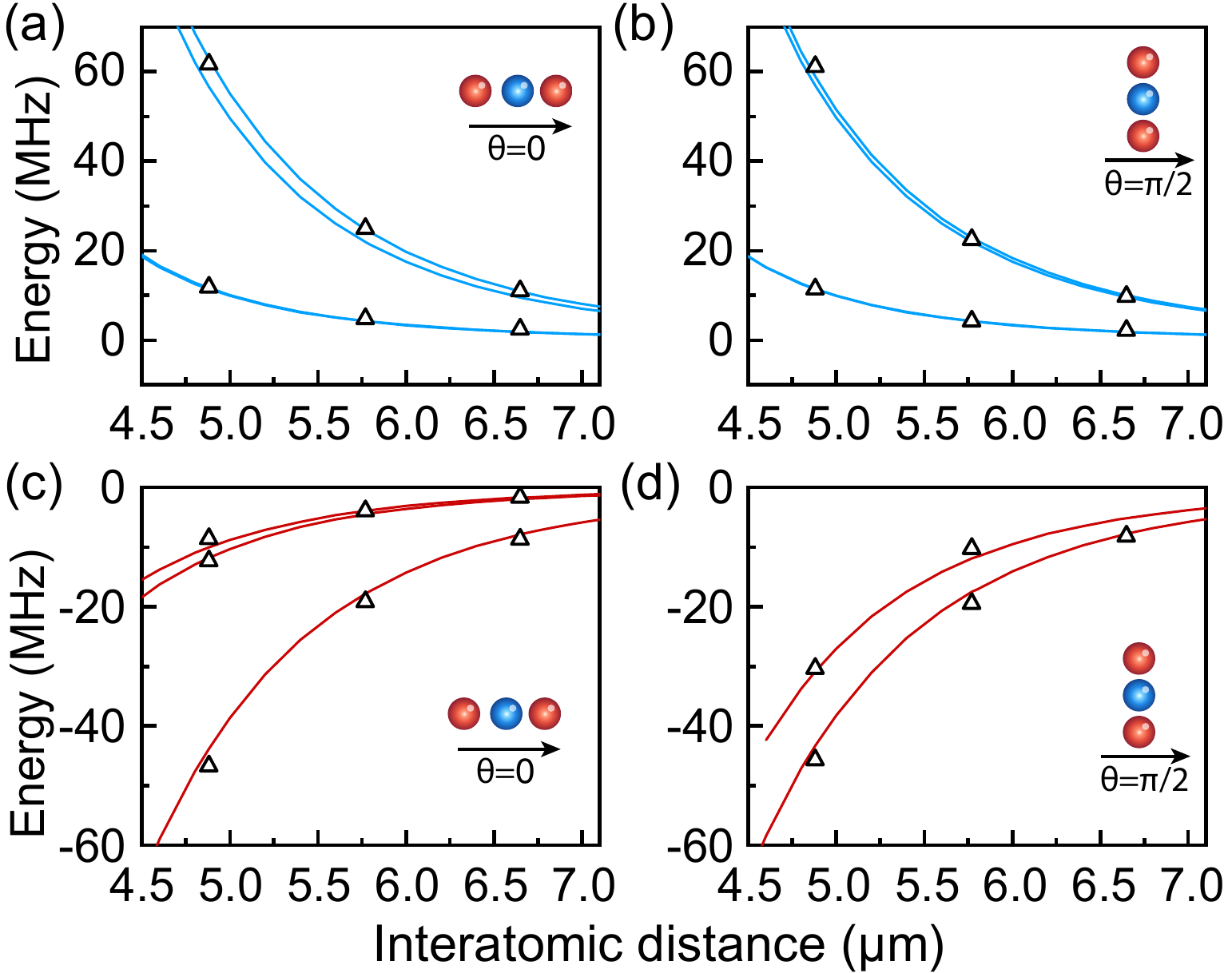}
\caption{Measured resonance energies and calculated three-atom eigenenergy shifts versus nearest-neighbor distance $R$. (a,b) $60S$--$61S$--$60S$ ($\Delta n=1$); (c,d) $59S$--$61S$--$59S$ ($\Delta n=2$). Left and right columns show parallel and perpendicular chains, respectively. Open triangles denote experimental resonance positions; solid curves denote eigenenergy branches of the full multichannel Hamiltonian. Only theoretical points with $w_k>0.05$ are displayed; lower-weight branches are not expected to be visible at the present signal-to-noise ratio. The energy reference is the noninteracting target product state.}
\label{fig:fig4}
\end{figure}

\textit{Multichannel three-atom model.---} To interpret the measured resonance energies, we construct the microscopic Hamiltonian at fixed atomic positions,
\begin{equation}
H=\sum_{i=a,b,c}h_i+\sum_{i<j}V_{ij}^{dd},
\label{eq:ham_abc}
\end{equation}
where $h_i$ is the internal single-atom Hamiltonian including fine structure and external-field shifts. Each pair operator is embedded in the common three-atom space, with
\begin{equation}
V_{ij}^{dd}=\frac{\bm d_i\cdot\bm d_j-3(\bm d_i\cdot\hat{\bm R}_{ij})(\bm d_j\cdot\hat{\bm R}_{ij})}{4\pi\varepsilon_0 R_{ij}^3}.
\end{equation}
Here $\bm d_i$ is the electric dipole operator and $\bm R_{ij}=\bm r_j-\bm r_i$. We retain relevant single-atom levels, including $S$ and $P$ manifolds, and construct a three-atom product basis restricted by a bare-energy window and the symmetries of the specified geometry. The projected Hamiltonian is diagonalized directly, retaining repeated mixing between different pairs without introducing a three-body fitting term.

For each eigenstate $|\Phi_k\rangle$ with energy $\mathcal E_k$, we calculate the shift $(\mathcal E_k-E_{\rm t}^{(0)})/h$ and the target-state weight
\begin{equation}
w_k=|\langle\psi_{\rm t}|\Phi_k\rangle|^2,
\end{equation}
where $|\psi_{\rm t}\rangle$ is the prepared three-Rydberg product state and $E_{\rm t}^{(0)}$ its noninteracting energy. The weight identifies branches with appreciable target-state character. We compare the calculated energy shifts with experimental peak detunings using the noninteracting target as the reference.

\begin{table}[htbp]
	\centering
	\caption{Comparison of the experimental peak positions (in MHz) with the numerically calculated eigenenergies for $59S$--$61S$--$59S$. }
	\begin{tabular}{cc|ccc|cc}
		\hline
		\multicolumn{2}{c|}{$R$ ($\mu$m)}  & \multicolumn{3}{c|}{$\theta=0$} & \multicolumn{2}{c}{$\theta=\pi/2$} \\
		\hline
		4.88 & Exp.  & -46.77    & -12.28    & -8.59     & -45.74    & -30.34   \\
		& Theo. & -43.79 & -11.83  & -10.07  & -43.35 & -30.89 \\
		& diff. & -2.98 & -0.45  & 1.48  & -2.39 & 0.55 \\
		5.77 & Exp.  & -19.18    & -3.92     &           & -19.44    & -10.21   \\
		& Theo. & -17.80 & -4.54  & -3.94   & -17.56 & -11.92 \\
		& diff. & -1.38 & 0.62  &    & -1.88 & 1.71 \\
		6.65 & Exp.  & -8.67     & -1.65     &           & -8.19     &          \\
		& Theo. & -7.92  & -1.96  & -1.72  & -7.80  & -5.16  \\
		& diff. & -0.75 & 0.31  &   & -0.39 &  \\
		\hline
	\end{tabular}
	\label{table}
\end{table}

Fig.~\ref{fig:fig4} compares the calculated branches with the measured peak positions. For $\Delta n=1$ [Figs.~\ref{fig:fig4}(a,b)], two principal groups of positive shifts decrease with increasing distance and exhibit similar behavior in the two orientations. In this case, the orbital exchange dominates other exchange processes, so that the $60S$--$61S$ two-body spectrum is nearly isotropic \cite{chen2026Rydberg}. For $\Delta n=2$ [Figs.~\ref{fig:fig4}(c,d)], the dominant branches have negative shifts and show a more pronounced orientation dependence, which originates from the electronic-spin exchanges \cite{chen2026Rydberg,LiZhai2026,CChen2026}. The detailed comparision is shown in Table \ref{table}. The parallel configuration displays closely spaced upper branches and a more strongly shifted lower branch, whereas the perpendicular configuration displays two separated dominant branches. The calculations capture the overall sign, distance dependence and splitting of the experimental resonances, although individual peak positions need not coincide exactly. In particular, the sign difference between the two rows is associated with the choice of principal quantum numbers, which leads to a repulsive (attractive) two-body interaction for $\Delta n=1$ $(2)$ \cite{chen2026Rydberg}.

The underlying mechanism is the coupling of the target $S$-state manifold to nearby pair states containing $P_{1/2}$ and $P_{3/2}$ components. Fine structure and the angular dependence of dipole matrix elements permit spin-dependent mixing and exchange of principal quantum numbers. Since different pair operators share internal degrees of freedom, the three-atom eigenstates incorporate correlated cross-pair pathways that cannot be inferred by adding isolated pair eigenenergies. The observed agreement supports this multichannel explanation without requiring an explicit microscopic three-body force. It does not exclude effective three-body operators after eliminating internal states; establishing such operators would require a separate, consistent low-energy projection and subtraction of independently determined one- and two-body contributions~\cite{Samajdar}.

\textit{Conclusion.---}
The spectra reported here show that the collective resonance pattern of three trapped Rydberg atoms in a dual-isotope array depends on chain geometry.
The approximately additive response for $\Delta n=4$ contrasts with the multiple, orientation-dependent resonances for $\Delta n=2$ and 1. The observed nonadditivity is a spectral consequence of off-diagonal exchange terms and of pairwise couplings acting on shared internal-state manifolds. These results demonstrate a spectroscopic signature of geometry-dependent cross-pair couplings in few-atom systems and motivate future investigations of emergent many-body physics with effective three-body couplings \cite{Samajdar,Chitra1995,Buchler2007,Cirac2013} and multiqubit operations \cite{Muller2026}. The geometry-dependent near-zero branch provides a knob for conditional double excitation and for calibrating cross-pair crosstalk in dual-species Rydberg gates.

\emph{Acknowledgments}---
This work is supported by the National Natural Science Foundation of China under grants No. 12241410, 12374251, U22A20257, 12121004, 92687207, the National Key Research and Development Program of China under Grant No. 2021YFA1402001, the National Innovation Program for Quantum Science and Technology of China under Grant No. 2023ZD0300401,  the Strategic Priority Research Program of the Chinese Academy of Sciences (CAS) XDB1690202, XDB1690201, the CAS Project for Young Scientists in Basic Research under Grant No. YSBR-055, the Major Program (JD) of Hubei Province under Grant No. 2023BAA020.

K.-P.W, Y.C., X.-Y.W. contributed equally to this work.

\end{document}